\documentclass[twocolumn,trackchanges]{aastex701}

\newcommand\latex{La\TeX}
\usepackage{xcolor}

\shorttitle{Characterizing the Helium Ionization Region}
\shortauthors{Mishra et al.}

\received{\today}
\revised{}
\accepted{}

\submitjournal{ApJ}

\begin{document}

\title{Asteroseismic Characterization of the Helium Ionization Region: Theoretical Consistency, and Expected Signature Detectability and Precision with PLATO}

\author[orcid=0009-0005-1629-6787,gname=Avdhesh,sname=Mishra]{Avdhesh Mishra} 
\affiliation{Department of Physics, Indian Institute of Technology (BHU), Varanasi 221005, India}
\email[show]{avdheshmishra.rs.phy23@itbhu.ac.in}

\author[orcid=0009-0004-8945-4574,gname=Advik,sname=Gupta]{Advik Gupta}
\affiliation{Department of Physics, Indian Institute of Technology (BHU), Varanasi 221005, India}
\email{advik.gupta.phy21@itbhu.ac.in}

\author[orcid=0000-0003-0970-6440,gname=Kuldeep,sname=Verma]{Kuldeep Verma}
\affiliation{Department of Physics, Indian Institute of Technology (BHU), Varanasi 221005, India}
\email[show]{kuldeep.phy@itbhu.ac.in}

\author[orcid=0000-0003-1687-3271,gname=Mark Lykke,sname=Winther]{Mark Lykke Winther}
\affiliation{Stellar Astrophysics Centre (SAC), Department of Physics and Astronomy, Aarhus University, Ny Munkegade 120, DK-8000 Aarhus, Denmark}
\email{mark@phys.au.dk}

\author[orcid=0000-0001-8237-7343,gname=Margarida S.,sname=Cunha]{Margarida S. Cunha}
\affiliation{Instituto de Astrof\'{\i}sica e Ci\^{e}ncias do Espa\c{c}o, Departamento de F\'{\i}sica, Universidade de Coimbra, Coimbra, 3004-516, Portugal}
\email{mcunha@astro.up.pt}

\author[orcid=0000-0003-4317-5460,gname=S\'{e}bastien,sname=Deheuvels]{S\'{e}bastien Deheuvels}
\affiliation{IRAP, Universit\'{e} de Toulouse, CNRS, CNES, UPS, 31400, Toulouse, France}
\email{sebastien.deheuvels@irap.omp.eu}

\author[orcid=0000-0001-9169-2599,gname=Martin Bo,sname=Nielsen]{Martin Bo Nielsen}
\affiliation{School of Physics and Astronomy, University of Birmingham, Birmingham B15 2TT, UK}
\email{m.b.nielsen.1@bham.ac.uk}

\author[orcid=0000-0003-1446-8934,gname=Reza,sname=Samadi]{Reza Samadi}
\affiliation{LIRA, Observatoire de Paris, Universit\'{e} PSL, CNRS, Sorbonne Universit\'{e}, Universit\'{e} Paris Cit\'{e}, 5 Place Jules Janssen, 92195 Meudon, France}
\email{reza.samadi@obspm.fr}

\author[orcid=0000-0002-8586-5411,gname=Rhita-Maria,sname=Ouazzani]{Rhita-Maria Ouazzani}
\affiliation{LIRA, Observatoire de Paris, Universit\'{e} PSL, CNRS, Sorbonne Universit\'{e}, Universit\'{e} Paris Cit\'{e}, 5 Place Jules Janssen, 92195 Meudon, France}
\email{rhita-maria.ouazzani@obspm.fr}

\author[orcid=0000-0003-4854-7550,gname=Daniel R.,sname=Reese]{Daniel R. Reese}
\affiliation{LIRA, Observatoire de Paris, Universit\'{e} PSL, CNRS, Sorbonne Universit\'{e}, Universit\'{e} Paris Cit\'{e}, 5 Place Jules Janssen, 92195 Meudon, France}
\email{daniel.reese@obspm.fr}

\author[orcid=0000-0003-4548-4347,gname=Kévin,sname=Belkacem]{K\'{e}vin Belkacem}
\affiliation{LIRA, Observatoire de Paris, Universit\'{e} PSL, CNRS, Sorbonne Universit\'{e}, Universit\'{e} Paris Cit\'{e}, 5 Place Jules Janssen, 92195 Meudon, France}
\email{kevin.belkacem@obspm.fr}

\author[orcid=0000-0003-0081-2466,gname=Marie Jo,sname=Goupil]{Marie Jo Goupil}
\affiliation{LIRA, Observatoire de Paris, Universit\'{e} PSL, CNRS, Sorbonne Universit\'{e}, Universit\'{e} Paris Cit\'{e}, 5 Place Jules Janssen, 92195 Meudon, France}
\email{MarieJo.Goupil@obspm.fr}

\author[orcid=0000-0002-7054-5669,gname=Brajesh,sname=Kumar]{Brajesh Kumar}
\affiliation{Udaipur Solar Observatory, Physical Research Laboratory, Dewali, Badi Road, Udaipur 313004, Rajasthan, India}
\email{brajesh@prl.res.in}

\author[orcid=0000-0002-1245-9148,gname=Pierre S.,sname=Houdayer]{Pierre S. Houdayer}
\affiliation{Univ Toulouse, CNRS, CNES, IRAP, 14, avenue \'{E}douard Belin, F-31400 Toulouse, France}
\email{pierre.houdayer@irap.omp.eu}

\begin{abstract}
Asteroseismology provides a powerful tool to probe the internal structure of solar-like stars. A key seismic diagnostic is the oscillatory signature in the mode frequencies produced by the helium ionization zone. However, relying on this signature invites skepticism due to an apparent inconsistency between theoretical assumptions regarding its origin and its derived location, alongside the fundamental difficulty of reliably detecting its intrinsically weak observational signal. In this study, we utilize a set of simulated light curves matching the anticipated data quality of the upcoming PLATO mission to test the internal consistency of the adopted helium glitch formalism. Furthermore, we show that reliable helium signature detection and robust associated parameter inferences are achievable, particularly for targets with effective temperatures in the range $T_\mathrm{eff} \in [5800, 6300]\,\mathrm{K}$. Specifically, we constrain the average amplitude of the helium signature, as well as the acoustic width and acoustic depth of the helium ionization region, with median precisions of 28\%, 29\%, and 16\%, respectively. We also find no statistically significant bias in the inferred parameters when surface effects are included in the simulations, thereby allowing them to serve as robust additional constraints in stellar modeling. Our tests across varying target magnitudes and observational baselines indicate that the PLATO mission will yield reliable detections of the ionization-region glitch signature across a large stellar sample. Using these measurements along with other spectroscopic and seismic observables in stellar modeling, we can ultimately constrain stellar helium abundances, providing a powerful means to unravel the chemical evolution of the Milky Way.
\end{abstract}


\section{Introduction}
\label{sec:Intro}
Asteroseismology, the study of resonant oscillation modes in stars, has emerged as a powerful tool for probing stellar interiors \citep{Aert10,Chap13}. The rapid development of asteroseismology has been driven primarily by high-precision photometric observations from space-based missions such as CoRoT \citep{Bagl09}, \textit{Kepler}/K2 \citep{Boru10,Howe14}, and TESS \citep{Rick14}, which have enabled precise measurements of oscillation frequencies for a large number of stars. Furthermore, the upcoming PLATO mission \citep{Raue25} is expected to deliver high-quality asteroseismic data for thousands of stars \citep{Goup24}.

Despite significant advances in the field, one of the major long-standing challenges in the modeling of observed oscillation frequencies is the so-called surface effect, which arises from an incomplete understanding of near-surface layers \citep[see, e.g.,][]{Chri91}. An approach to deal with this issue is to apply a (semi-)empirical correction to the model frequencies \citep[see, e.g.,][]{Kjel08,Ball14}, while the alternative is to use nearly surface-independent diagnostics, such as frequency ratios \citep{Roxb03} and seismically inferred properties of the helium ionization region \citep{Mazu14,Verm17,Verm19}. Although core-sensitive frequency ratios have been used to constrain the central mixed mass in stars with convective cores \citep[see, e.g.,][]{Silv13, Dehe16}, the stellar envelope remained relatively unconstrained seismically until the recent adoption of complementary diagnostics, such as the properties of the helium ionization region, in the stellar modeling \citep{Verm17,Farn20,Verm22}. 

Abrupt variations, or glitches, in the acoustic structure of solar-like main-sequence stars---such as those located in the helium ionization region and at the base of the convective envelope---introduce characteristic oscillatory signatures in the mode frequencies, $\nu$, as a function of radial order, $n$ \citep{Goug88,Voro88,Goug90}. Because these oscillatory signatures possess very small amplitudes relative to the frequency contributions of the smooth background equilibrium structure, their reliable detection necessitates high-quality asteroseismic data. In fact, the signature originating at the base of the convection zone exhibits a smaller amplitude than the helium glitch and is further complicated by aliasing \citep{Mazu01}, making its reliable detection challenging \citep{Mazu14,Verm17}. However, the helium glitch signature is frequently detected and utilized to characterize the helium ionization region, though the precise structural interpretation of the inferred parameters remains non-trivial. While theoretical frameworks were designed to exploit the seismic signature of a structural perturbation located in the second helium ionization region \citep[see, e.g.,][]{Mont98,Houd07}, inferences relying on these formulations typically yield an acoustic location between the two helium ionization zones \citep{Broo14,Verm14b,Advi25}. This motivates a direct test of the consistency between the adopted frequency-domain parametrization and the corresponding structural perturbation. Furthermore, a critical assessment of the systematic uncertainties associated with the inferred properties of the helium ionization zone is currently lacking.

In this study, we generate synthetic light curves with a photometric quality comparable to that anticipated from the PLATO mission to identify the parameter space in which the helium glitch signature is detectable, quantify the precision of the helium glitch parameters, and investigate the associated systematic uncertainties and inconsistencies. Furthermore, we perform tests to assess the impact of the target's apparent visual magnitude and the light-curve baseline on helium signature detection. We also investigate whether surface effects significantly influence the inferred helium glitch parameters. Finally, we emphasize that this work focuses on detecting and characterizing the helium glitch signature; using the helium glitch parameters along with other standard observables in stellar modeling to test the accuracy of the inferred stellar properties, particularly the helium abundance, will be part of a subsequent study.

This paper is organized as follows. Section~\ref{sec:Simu_data} details the generation of the synthetic data, including light curves and oscillation frequencies. Section~\ref{sec:Ionisation_Theory} discusses the helium glitch observables. We present our results in Section~\ref{sec:Results}, and summarize our conclusions in Section~\ref{sec:Conclusion}.

\section{Simulated Data}
\label{sec:Simu_data}

\subsection{Light curve}
\label{sec:Lightcurve}
The simulated light curves are generated using the PLATO Solar-like Light-curve Simulator \citep[PSLS version 1.9;][]{Samd19}, a Python-based tool designed to produce simulated photometric time series of solar-like main-sequence oscillators representative of PLATO targets. The simulator provides users with a flexible framework for specifying a wide range of stellar-, observational-, and noise-related inputs. This includes stellar parameters such as effective temperature ($T_\mathrm {eff}$) and surface gravity ($\log g$), as well as observational configurations like cadence, number of camera groups, duty cycle (including quarterly interruptions), and noise characteristics. PSLS also allows the inclusion (or exclusion) of multiple sources of stellar variability, such as oscillations, granulation, stellar activity, rotation-induced modulation, flares, and planetary transits.

Since PSLS requires stellar models and corresponding adiabatic oscillation frequencies to simulate the light curves of oscillating stars, we constructed a grid of models using the Modules for Experiments in Stellar Astrophysics \citep[MESA version 23.05.1;][]{Paxt19}. We used the same input physics as in A. Singh et al. (subm.), which is described in Appendix~\ref{sec:Input_physics} for the reader's convenience. The grid spans a wide parameter space in stellar mass ($M$), initial metallicity ($[\mathrm{Fe}/\mathrm {H}]_i$), initial helium abundance ($Y_i$), mixing-length parameter ($\alpha_\mathrm{MLT}$), and overshoot parameter ($f_\mathrm{OV}$), as can be seen in Table~\ref{tab:grid}. We computed 50 evolutionary tracks by randomly and uniformly sampling the above parameter space using quasi-random numbers \citep{Sobo67}. Each evolutionary track was computed until the central hydrogen mass fraction reached a threshold, $X_c = 10^{-4}$, sampling the full main-sequence. For all models, we computed the theoretical frequencies required by PSLS using the Aarhus Adiabatic Pulsation Package \citep[ADIPLS;][]{Chri08}.

\begin{deluxetable}{lc}
\caption{Parameter space for the calculation of the MESA stellar model grid. \label{tab:grid}}
\tablehead{\colhead{Parameter} & \colhead{Range}}
\startdata
$M$ ($M_\odot$)                    & $[0.7, 1.8]$ \\
$[\mathrm{Fe}/\mathrm{H}]_i$ (dex) & $[-0.6, 0.5]$ \\
$Y_i$                              & $[0.22, 0.36]$ \\
$\alpha_\mathrm{MLT}$              & $[1.4, 2.4]$ \\
$f_\mathrm{OV}$\tablenotemark{a}   & $[0.005, 0.045]$
\enddata
\tablenotetext{a}{The associated MESA parameter $f_0$ was fixed at $0.005$.}
\end{deluxetable}

\begin{figure*}
    \plotone{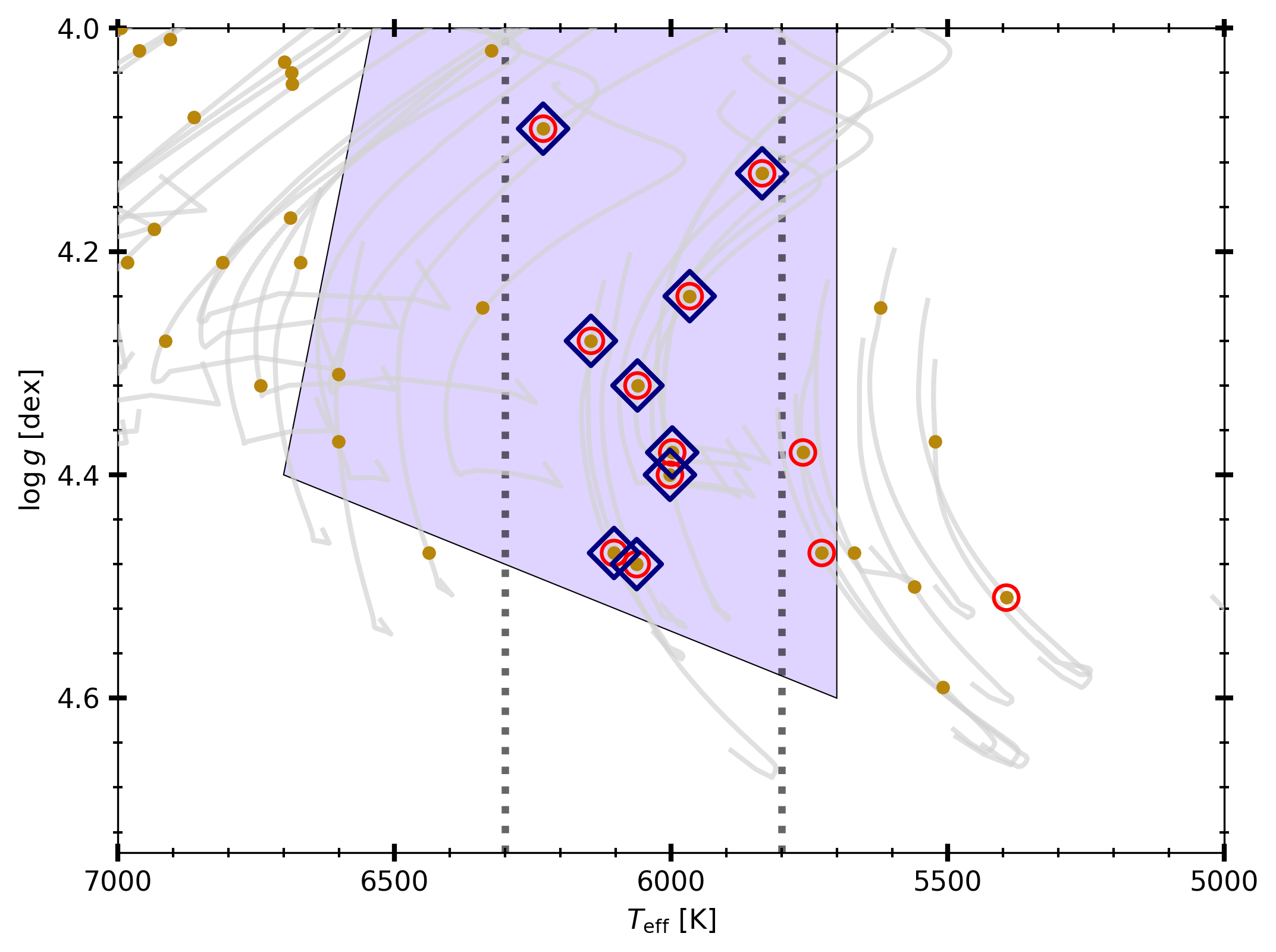}
    \caption{Kiel diagram illustrating the successive selection of targets. The yellow points represent the 36 (out of 50) targets that fulfill the requirements on effective temperature, surface gravity, and age, while the gray curves show the underlying evolutionary tracks. Among these, the 12 targets with high-quality seismic data are highlighted by red circles (see the text for details). The blue diamonds represent our final sample of 9 targets, which exhibit a sufficiently strong helium signature for its reliable detection. The vertical dotted lines indicate the effective temperature range $5800 \ \mathrm{K} \leq T_\mathrm{eff} \leq 6300 \ \mathrm{K}$. The shaded region denotes the parameter space where the surface correction can be applied in PSLS.}
\label{fig:Kiel}
\end{figure*}

We randomly select one model from each evolutionary track, yielding a total of 50 targets. Main-sequence stars cooler than 5000 K are typically too faint for PLATO to detect and characterize their oscillation spectra precisely, regardless of their apparent visual magnitude, whereas those hotter than 7000 K possess shallow or absent convective envelopes and are therefore unlikely to exhibit solar-like oscillations. Consequently, we restrict our targets to effective temperatures in the range of 5000 to 7000 K. Furthermore, since our objective is to characterize the helium ionization region using pure p-mode oscillation frequencies, we exclude targets with $\log g < 4$ along with $X_c > 10^{-4}$) to definitively avoid the potential presence of modes of dual p- and g-character. We also impose an upper age limit of $t_\mathrm{age} = 14$ Gyr to exclude targets older than the age of the Universe. Applying these selection criteria, we retain 36 of the 50 stellar models indicated by the yellow dots in Figure~\ref{fig:Kiel}.

For all retained targets, we used PSLS to generate synthetic light curves, using aperture-based photometry, with a 2-year baseline (quarter lengths in days: 90, 95, 89, 97, 84, 95, 89, 97), a cadence of 25 s, and an integration time of 21 s. Each quarter begins with a 2-day observational gap to accommodate spacecraft rolls and commissioning. Additionally, throughout the quarter, 20-minute gaps are introduced every $72 \pm 2$ hours to simulate spacecraft momentum dumps.

\begin{figure}  
    \plotone{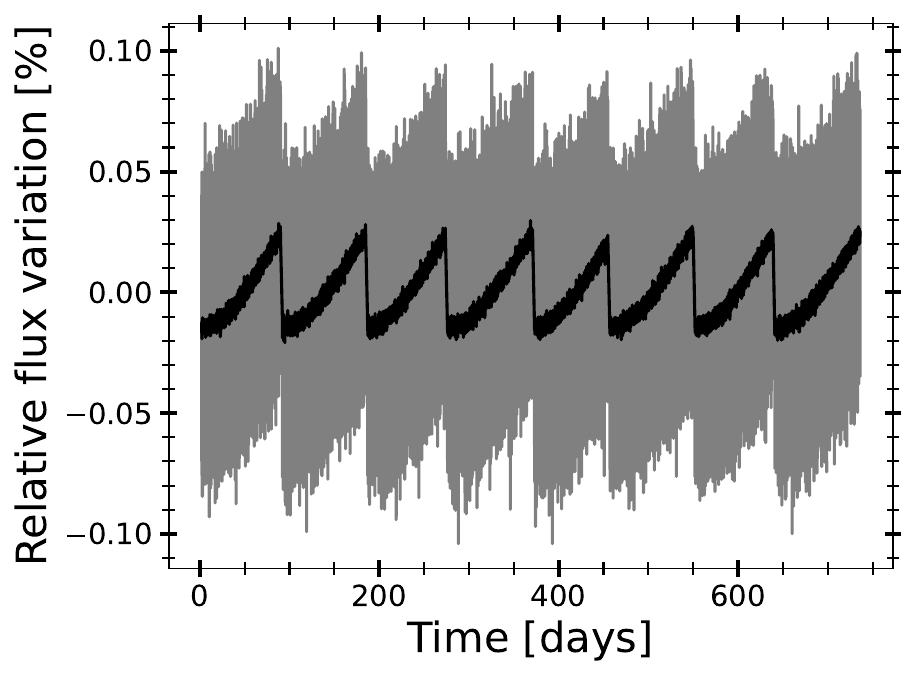}
    \plotone{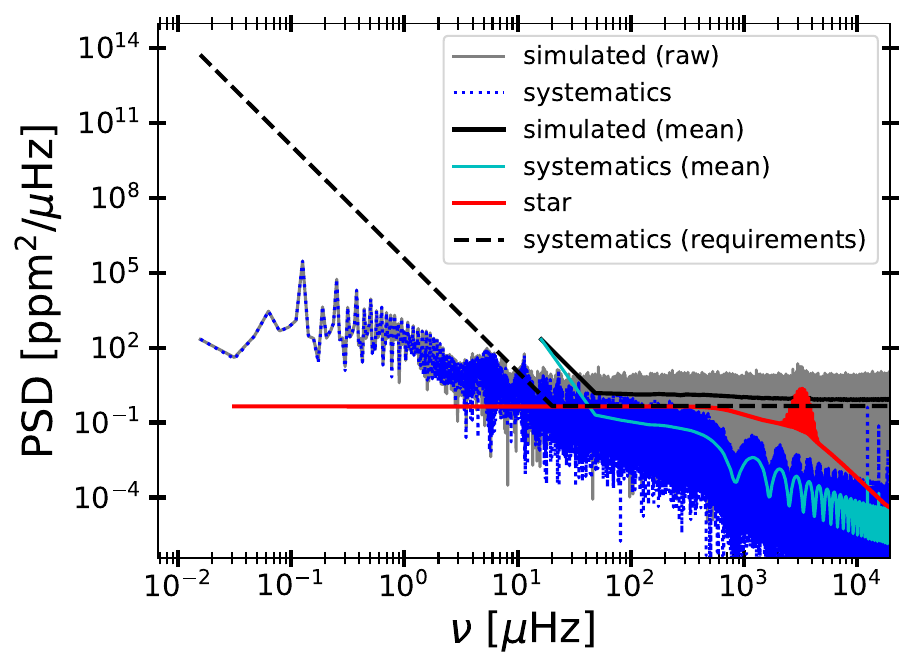}
    \caption{Simulated data generated by PSLS for a representative target (ID 209105). \textbf{Top}: The gray curve represents the raw light curve, while the black curve shows the corresponding one-hour averaged light curve. \textbf{Bottom}: The solid gray curve represents the raw power spectral density, while the solid black curve represents its mean obtained by binning the raw data over frequency on a linear scale. The red curve highlights the intrinsic stellar contribution to the PSD from granulation and solar-like oscillations. The blue dotted and solid cyan curves represent the raw and mean instrumental systematic noise, respectively. The dashed black curve indicates the maximum expected systematic noise for the PLATO mission.}
    \label{fig:Lcpsd}
\end{figure}

 We assumed the targets have an apparent visual magnitude $V = 9$. The simulation injected solar-like oscillations, modeled granulation following the prescription of \citet{Kali24}, and incorporated surface effects following \citet{Sono15} where feasible (within the applicable $T_{\mathrm{eff}}-\log g$ range). Note that PSLS does not apply a surface correction to targets located outside the shaded region in Figure~\ref{fig:Kiel}, as the adopted prescription is not calibrated beyond this region, leaving 21 targets in our sample without this correction. The simulated light curves include magnitude-dependent photometric noise and instrumental systematics, including residual errors associated with pointing jitter and drift after correction, as described in \citet{Samd19}. Additional sources of photometric variability---such as rotational modulation, starspots, flares, and planetary transits---were omitted, as they are not relevant to the current analysis. Additional PSLS input parameters are listed in Table~\ref{tab:lc_sim}. Figure~\ref{fig:Lcpsd} illustrates a simulated light curve and its associated power spectral density (PSD) for a representative target (ID 209105), which we adopt as our reference target. The six-digit target IDs are generated using an encoding scheme: observation duration in years (digit 1), apparent magnitude (digits 2–3), surface correction flag (digit 4; 1 if applied, 0 otherwise), and a unique serial number (digits 5–6). 

While the above configuration serves as our reference setup throughout the study, Section~\ref{sec:Sur_eff} investigates the impact of the surface effect on the helium glitch properties by comparing them with and without it. Additionally, Section~\ref{sec:Obs_cond} assesses the robustness of the helium signature detection by individually varying the apparent visual magnitude ($V = 8$ and 10) and the observing baseline (1 yr).   

\begin{deluxetable}{lc}
\tablecaption{Input parameters used in PSLS to generate the synthetic light curves. Additional parameter values and modeling details are provided in the text. \label{tab:lc_sim}}
\tablehead{
\colhead{Parameter} & \colhead{Value}
}
\startdata
Number of camera groups & 4 \\
Number of cameras per group & 6 \\
Time shift between groups [s] & 6.25 \\
Amplitude drift level & ``Any" \\
Pulsation model & ``Single"
\enddata
\end{deluxetable}

\subsection{Individual frequency}
\label{sec:Frequency}
Using PBjam, an open-source Python package for the automated analysis of solar-like power spectra \citep{Niel21,Niel25}, we determined the individual oscillation frequencies by fitting a parametric model to the PSLS-generated PSD within an MCMC-based Bayesian framework. The PBjam pipeline operates in two distinct stages: initial mode identification followed by precise frequency determination. In addition to PSD, the code requires the following mandatory inputs, for selecting a suitable prior sample: effective temperature, Gaia color index ($G_\mathrm{BP} - G_\mathrm{RP}$), large frequency separation ($\Delta\nu$), and frequency of maximum oscillation power ($\nu_\mathrm{max}$), along with their respective uncertainties. We adopted conservative uncertainties of 85 K, 0.1 dex, 5 $\mu\mathrm{Hz}$, and 50 $\mu\mathrm{Hz}$ on $T_\mathrm{eff}$, $G_\mathrm{BP} - G_\mathrm{RP}$, $\Delta\nu$, and $\nu_\mathrm{max}$, respectively. The $T_\mathrm{eff}$ and $G_\mathrm{BP} - G_\mathrm{RP}$ values were taken directly from the underlying model, while $\Delta\nu$ and $\nu_{\max}$ were estimated from model properties using standard asteroseismic scaling relations \citep{Kjel95}. In rare instances where PBjam incorrectly identifies modes or encounters convergence issues, these problems can be mitigated by supplying additional optional parameters that describe the oscillation frequency pattern, such as the phase ($\epsilon_p$). We estimated $\epsilon_{p}$ using the asymptotic relation \citep{tous80}:
\begin{equation}
\nu_{n,l} = \Delta\nu \left( n + \frac{\ell}{2} + \epsilon_{p} \right).
\label{eq:nu_delta_nu}
\end{equation}
Specifically, we perform a linear fit to the radial-mode frequencies ($\ell = 0$) as a function of the radial order $n$ and use the inferred slope and intercept to derive $\epsilon_{p}$.

We used PBjam to infer the individual oscillation frequencies for all 36 targets. While we downsampled the PSD by a factor of 2 for certain targets to expedite mode identification at the first stage, the final fit was executed on the original, unbinned PSD. The choices of inputs described above are sufficient for mode identification for most targets. However, some targets require manual tuning, such as tightening the uncertainties on the stellar parameters, particularly $T_\mathrm{{eff}}$ and $G_\mathrm{BP} - G_\mathrm{RP}$.

\begin{figure} 
    \plotone{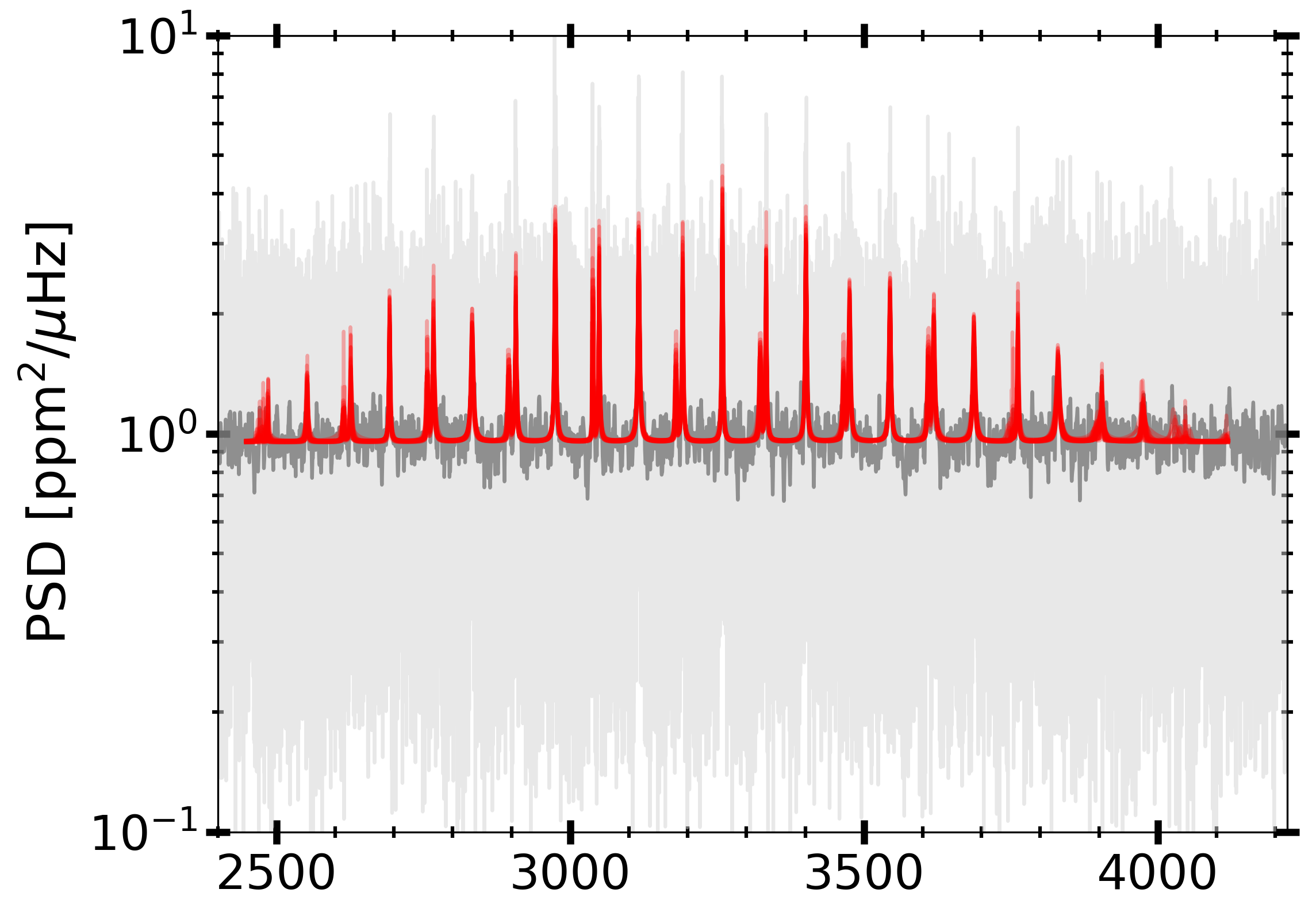}
    \plotone{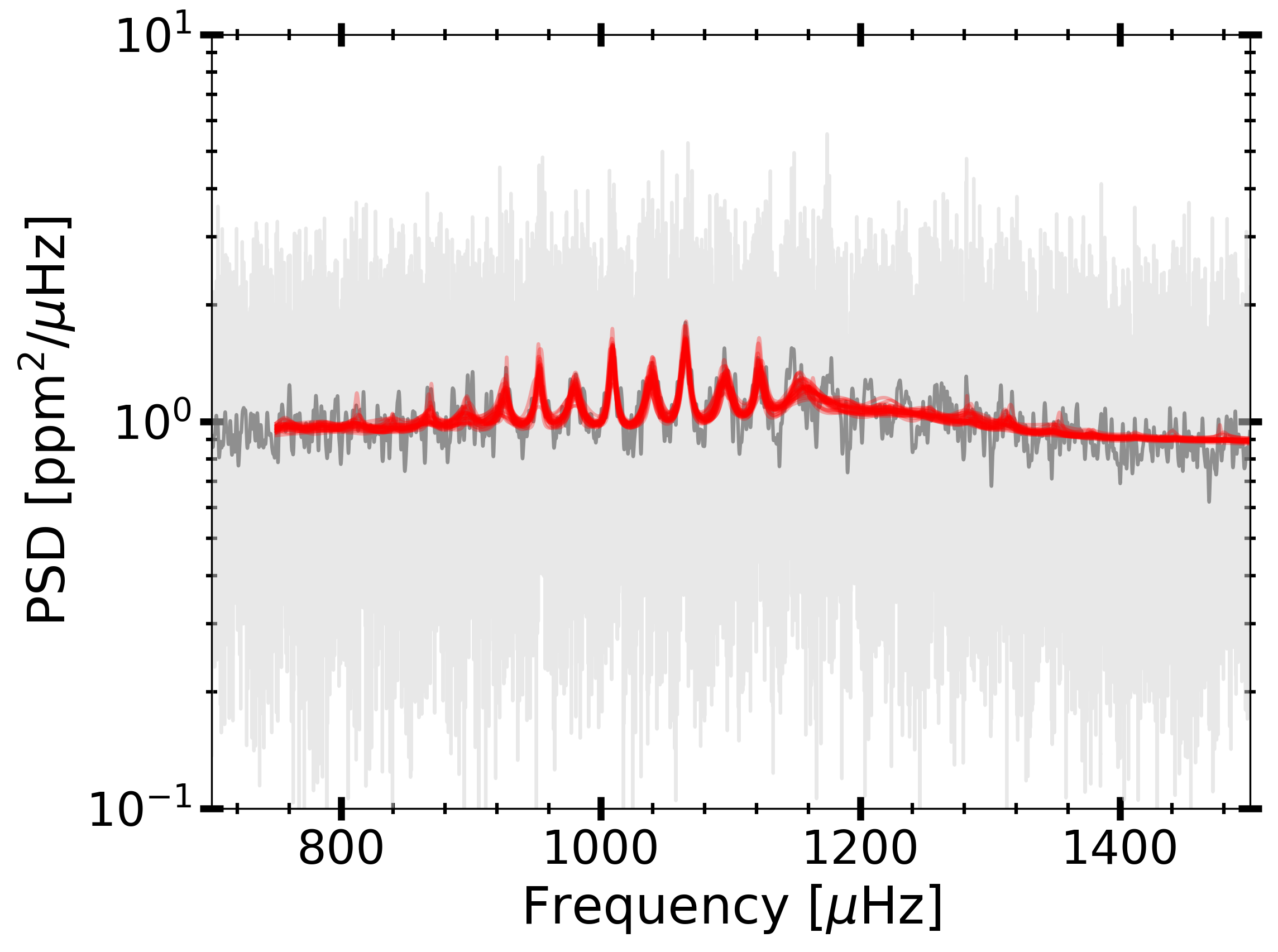}
    \caption{PBjam fitting results for two targets. \textbf{Top}: A target exhibiting a high signal-to-noise power spectrum (ID 209105). \textbf{Bottom}: A target with a low signal-to-noise power spectrum (ID 209011). In both panels, the light and dark gray curves represent the observed power spectral density with light and heavy smoothing, respectively, and the red curves denote the best-fit models derived from the posterior distribution.}
    \label{fig:Pbjam_spectrum}
\end{figure}

We examined the fitted PSDs of all targets and broadly grouped them into two categories. The first group consists of power spectra with high signal-to-noise (S/N) and narrow mode linewidths (top panel of Figure~\ref{fig:Pbjam_spectrum}), whereas the second group features targets with low S/N and broad mode linewidths, causing the raw PSD to appear continuous on the shown y-scale (bottom panel of Figure~\ref{fig:Pbjam_spectrum}). Since the seismic signature of the helium ionization zone is intrinsically weak \citep[see, e.g.,][]{Mazu14,Verm17}, high-quality oscillation data are essential for its reliable detection. Therefore, we classify targets into this first group and study their helium signatures only if they exhibit at least five consecutively identified radial orders for harmonic degrees $\ell = 0, 1,$ and $2$, with frequency uncertainties below $1.5 \ \mu\mathrm{Hz}$ at the extremes of the detected range. This selection yields a subset of 12 targets (indicated by red circles in Figure~\ref{fig:Kiel}), which we retain for further study of the helium ionization zone properties.

\section{Observable properties of the helium ionization region}
\label{sec:Ionisation_Theory}
\begin{figure*}
    \plotone{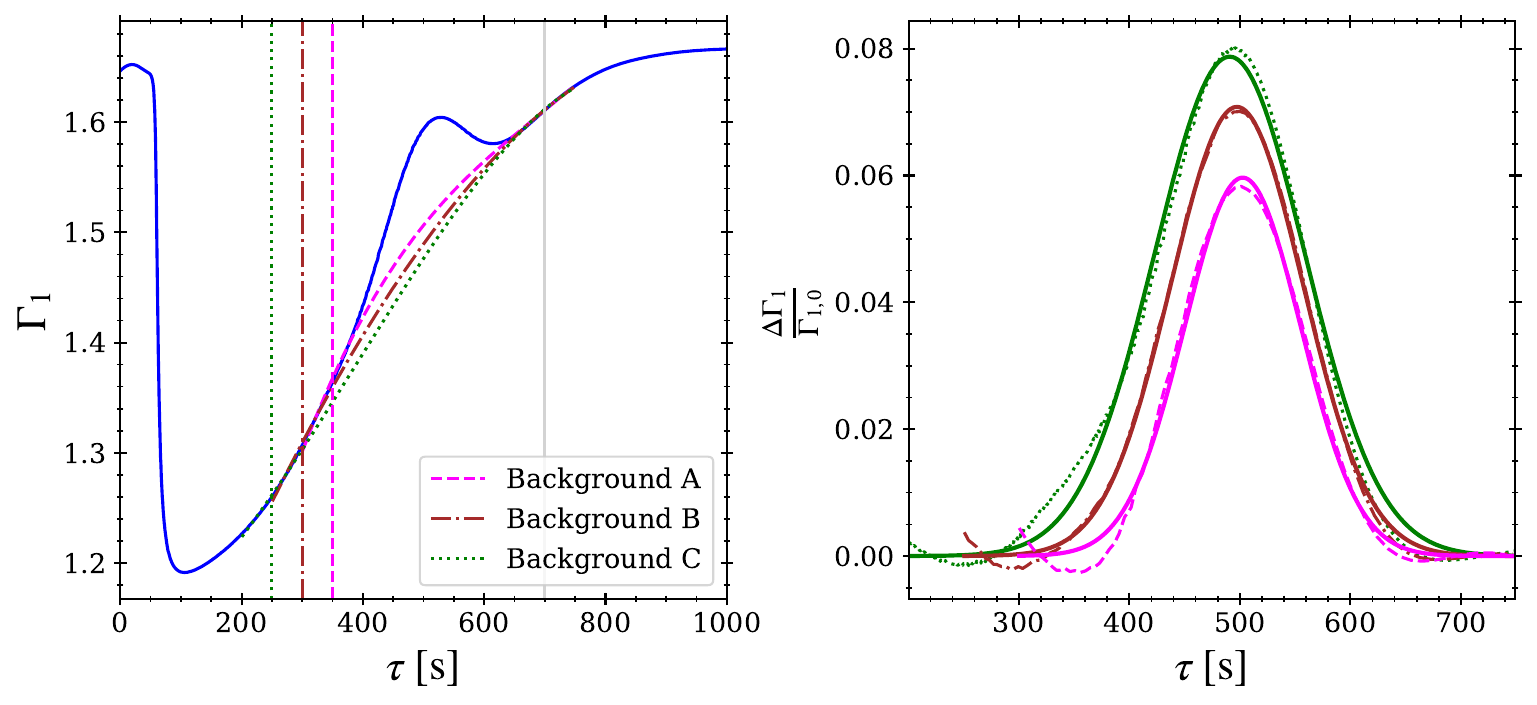}
    \caption{First adiabatic index as a function of acoustic depth for the underlying model of our reference target (ID 209105). \textbf{Left}: The solid blue curve represents the first adiabatic index. The solid vertical line marks the center of the right segment, while the dashed, dot-dashed, and dotted vertical lines indicate the centers of the three left segments. The three non-solid curves represent distinct backgrounds, labeled A, B, and C in the legend. \textbf{Right}: The relative differences between the $\Gamma_1$ profile and backgrounds A, B, and C near the peak are displayed using these same three line styles. The solid magenta, brown, and green curves denote the Gaussian fits to these differences.}
    \label{fig:Gamma1_profile}
\end{figure*}

The oscillation frequencies of solar-like main-sequence stars encode signatures of both the base of the convection zone and the helium ionization zone. However, in this study, we focus on the signature of the helium ionization zone, because it exhibits a relatively stronger amplitude and can be more reliably detected. Although this signature has been historically modeled as the contribution from the second helium ionization zone on the theoretical side \citep{Goug90,Mont98,Houd07}, the inferences based upon them provide a location between the two helium ionization stages, where the $\Gamma_1$ profile displays a localized hump/peak \citep{Broo14,Verm14b,Advi25}. Assuming the hump in the $\Gamma_1$ profile, relative to a smooth background $\Gamma_{1,0}$ (see Figure~\ref{fig:Gamma1_profile}), can be approximated by a Gaussian function of acoustic depth $\tau$:
\begin{equation}
    \label{eq:delta_gamma_by_gamma}
    \frac{\Delta \Gamma_1}{\Gamma_{1,0}} =
    \frac{1}{\sqrt{2\pi}}
    \frac{\Gamma_\mathrm{{He}}}{\Delta_\mathrm{{He}}}
    \exp\left[
    -\frac{(\tau - \tau_\mathrm{{He}})^2}
    {2\Delta_\mathrm{{He}}^2}
    \right],
\end{equation}
where $\Delta\Gamma_1 = \Gamma_1 - \Gamma_{1,0}$ denotes the deviation of $\Gamma_1$ from the smooth background profile, $\Gamma_\mathrm{He}/\Delta_\mathrm{He}$ characterizes the peak height, while $\Delta_\mathrm{He}$ and $\tau_\mathrm{{He}}$ measure its acoustic width and depth, respectively. Such a Gaussian perturbation in the $\Gamma_1$ profile induces a frequency shift given by \citep{Houd07}:  
\begin{equation}
\label{eq:delta_nu_he}
\delta \nu_\mathrm{{He}} = A_\mathrm{{He}} \nu
e^{-8\pi^{2}\Delta_\mathrm{{He}}^{2}\nu^{2}}
\sin\left(4\pi \tau_\mathrm{{He}}\nu + \phi_\mathrm{{He}}\right),
\end{equation}
where the amplitude $A_\mathrm{He} = \frac{1}{2} \Gamma_\mathrm{He} T^{-1}$, $T$ is the total acoustic radius of the star, and $\phi_\mathrm{He}$ is a phase constant. Therefore, detecting the helium signature and measuring the observables $A_\mathrm{He}$, $\Delta_\mathrm{He}$, $\tau_\mathrm{He}$, and $\phi_\mathrm{He}$ allows us to characterize the assumed Gaussian $\frac{\Delta \Gamma_1}{\Gamma_1}$ peak. Specifically, these parameters directly yield the peak's width ($\Delta_\mathrm{He}$), location ($\tau_\mathrm{He}$), and height $\left(\eta_\mathrm{He} = \sqrt{\frac{2}{\pi}} \frac{T A_\mathrm{He}}{\Delta_\mathrm{He}}\right)$. Note that since Equation~\ref{eq:delta_gamma_by_gamma} models the $\Gamma_1$ hump rather than the conventional dip in the second helium ionization zone, the expression differs in sign, an effect that is absorbed into $\phi_\mathrm{He}$ within the frequency shift (Equation~\ref{eq:delta_nu_he}).

As demonstrated in Section~\ref{sec:Results}, both $A_\mathrm{He}$ and, consequently, $\eta_\mathrm{He}$ are poorly constrained due to their strong correlation with $\Delta_\mathrm{He}$. A widely used alternative is to evaluate the amplitude averaged over the observed frequency range $[\nu_1, \nu_2]$ \citep{Basu04,Verm14,Verm19,Verm22}: 
\begin{eqnarray}
\label{eq:avg_amp}
\langle A_\mathrm{{He}} \rangle &=& \frac{1}{\nu_2 - \nu_1}\int_{\nu_1}^{\nu_2} A_\mathrm{{He}} \nu e^{-8\pi^{2}\Delta_\mathrm{{He}}^{2}\nu^{2}}
d\nu \nonumber \\
&=& \frac{A_\mathrm{{He}} \left[ e^{-8\pi^2 \Delta_\mathrm{{He}}^2 \nu_1^2} - e^{-8\pi^2 \Delta_\mathrm{{He}}^2 \nu_2^2} \right]}{16\pi^2 \Delta_\mathrm{{He}}^2 (\nu_2 - \nu_1)}.
\end{eqnarray}
This average amplitude effectively measures the total area under the decaying envelope of the oscillatory signature, making it well constrained and far less correlated with $\Delta_\mathrm{He}$ (see Section~\ref{sec:Results}). Moreover, it correlates strongly with the surface helium abundance \citep{Basu04,Verm14}. For these reasons, $\langle A_\mathrm{He} \rangle$, $\Delta_\mathrm{He}$, and $\tau_\mathrm{He}$ are the preferred set of helium glitch observables in stellar modeling, as they can be consistently calculated for both observations and models using their respective oscillation frequencies. Unlike $\eta_\mathrm{He}$, $\langle A_\mathrm{He} \rangle$ is not a local quantity directly visible in the $\Gamma_1$ profile. Nevertheless, it can be calculated within the adopted formalism from the structural estimates of $\eta_\mathrm{He}$ and $\Delta_\mathrm{He}$. In Section~\ref{sec:Self_cons}, we first use $\eta_\mathrm{He}$, $\Delta_\mathrm{He}$, and $\tau_\mathrm{He}$ for the direct structural comparison, followed by an evaluation of $\langle A_\mathrm{He}\rangle$.

\begin{figure*}
    \plotone{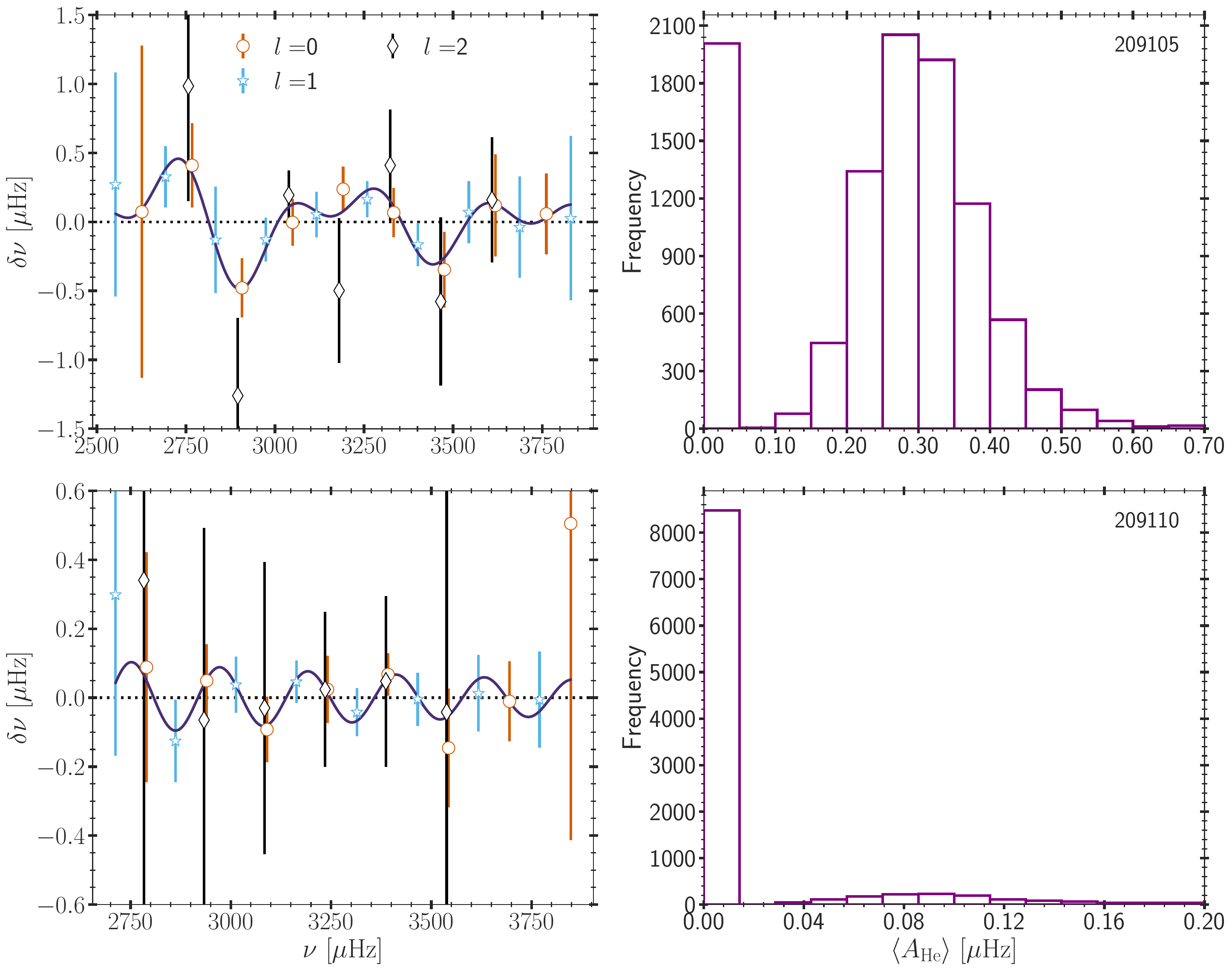}
    \caption{Combined fits to the signatures of the helium ionization zone and the base of the envelope convection zone for two targets: 209105 (top panels) and 209110 (bottom panels). The left panels display the model fits to the original simulated data (rather than to any individual Monte Carlo realization), while the right panels present the corresponding distributions of the average amplitude of the helium signature obtained using Monte Carlo simulations. The circles, stars, and diamonds denote the observed radial, dipole, and quadrupole modes, respectively. The solid indigo curves represent the best-fitting models, and the dotted lines indicate the zero level.}
    \label{fig:He_sign_compare}
\end{figure*}

\section{Results}
\label{sec:Results}
Various analytical techniques have been developed to isolate the helium signature \citep[see, e.g.,][]{Basu94, Mont98, Verm22, Houd22}. We extracted this signature using a well-established approach described as Method A in \citet{Verm22}, which is implemented in the publicly available GlitchPy code\footnote{\url{https://github.com/kuldeepv89/GlitchPy}}. This method directly fits the frequencies using a smooth component given by a polynomial of degree five---constrained by a third derivative regularization term in the definition of the cost function to limit its flexibility---alongside oscillatory terms associated with the helium (Equation~\ref{eq:delta_nu_he}) and convection-zone glitches. The regularization term penalizes rapid variations in the smooth component through its derivatives, with the associated parameter $\lambda_\mathrm{A}$ controlling the relative weight of this term. Increasing $\lambda_\mathrm{A}$ enforces a progressively smoother background component and can result in underfitting (i.e. a large chi-square), introducing biases in the inferred parameters, whereas smaller values can lead to overfitting and degeneracies among the fitted parameters, inflating their uncertainties. An optimal value of $\lambda_\mathrm{A}$ can be determined by monitoring the decrease in parameter uncertainties alongside the increase in chi-square as $\lambda_\mathrm{A}$ increases \citep[see e.g.][]{Verm14}. We adopted a more conservative regularization parameter of $\lambda_\mathrm{{A}} = 2$, rather than their original value of $\lambda_\mathrm{{A}} = 7$. While it is unknown whether the larger value introduces significant systematic errors, this reduction provides greater confidence that our inferred parameters remain unbiased, at the acceptable cost of a slight decrease in formal precision.

\begin{deluxetable*}{lccccccccc}
\tablecaption{Underlying stellar model parameters for the final sample of nine targets.\label{tab:fundamental_params}}
\tablehead{
\colhead{Star ID} &
\colhead{$M$ [$M_\odot$]} &
\colhead{$Y_i$} &
\colhead{$[\mathrm{Fe}/\mathrm{H}]_i$ [dex]} &
\colhead{$\alpha_\mathrm {MLT}$} &
\colhead{$f_\mathrm {ov}$} &
\colhead{Age [Gyr]} &
\colhead{$T_\mathrm {eff}$ [K]} &
\colhead{$\log g$ [dex]} &
\colhead{$[\mathrm{Fe}/\mathrm{H}]$ [dex]}
}
\startdata
209101 & 1.000 & 0.290 &            $-0.050$ & 1.900 & 0.025 & 1.572 & 6062 & 4.48 &            $-0.076$ \\
209102 & 0.925 & 0.308 &            $-0.188$ & 1.525 & 0.040 & 3.703 & 6002 & 4.40 &            $-0.262$ \\
209103 & 1.113 & 0.334 & $\hphantom{-}0.294$ & 1.588 & 0.008 & 3.317 & 5966 & 4.24 & $\hphantom{-}0.186$ \\
209104 & 1.188 & 0.281 & $\hphantom{-}0.156$ & 1.463 & 0.043 & 0.263 & 5997 & 4.38 & $\hphantom{-}0.148$ \\
209105 & 1.038 & 0.246 &            $-0.119$ & 2.213 & 0.033 & 3.034 & 6103 & 4.47 &            $-0.155$ \\
209106 & 1.237 & 0.316 & $\hphantom{-}0.431$ & 1.713 & 0.013 & 1.303 & 6060 & 4.32 & $\hphantom{-}0.385$ \\
209107 & 1.556 & 0.268 &            $ 0.466$ & 2.306 & 0.036 & 2.757 & 6230 & 4.09 &  $\hphantom{-}0.401$\\
209108 & 1.331 & 0.251 & $\hphantom{-}0.328$ & 1.931 & 0.041 & 5.239 & 5835 & 4.13 & $\hphantom{-}0.266$ \\
209109 & 0.793 & 0.294 &            $-0.428$ & 2.244 & 0.039 & 11.697 & 6144 & 4.28 &       $-0.554$ \\
\enddata
\end{deluxetable*}

\begin{deluxetable*}{lcclcclcclcc}
\tablecaption{Helium ionization region properties for the final sample of nine targets. The ``inferred'' values are derived by analyzing the helium signature, while the ``$\Gamma_1$ profile'' values represent the properties of the $\Gamma_1$ peak in the underlying stellar models. For $\langle A_\mathrm{He}\rangle$, the values presented in the ``$\Gamma_1$ profile'' column are calculated using the $\eta_{\mathrm{He}}$ and $\Delta_{\mathrm{He}}$ parameters derived directly from the $\Gamma_1$ profile (see Section~\ref{sec:Self_cons}).}\label{tab:glitch_params}
\tablecolumns{12}
\tablehead{
\colhead{Star ID} &
\multicolumn{2}{c}{$\eta_\mathrm{He}$} &
\colhead{} &
\multicolumn{2}{c}{$\Delta_\mathrm{He}$ [s]} &
\colhead{} &
\multicolumn{2}{c}{$\tau_\mathrm{He}$ [s]} &
\colhead{} &
\multicolumn{2}{c}{$\langle A_\mathrm{He}\rangle$ [$\mu$Hz]}\\
\cline{2-3}\cline{5-6}\cline{8-9}\cline{11-12}
&
\colhead{Inferred} &
\colhead{$\Gamma_1$ profile} &
\colhead{} &
\colhead{Inferred} &
\colhead{$\Gamma_1$ profile} &
\colhead{} &
\colhead{Inferred} &
\colhead{$\Gamma_1$ profile} &
\colhead{} &
\colhead{Inferred} &
\colhead{$\Gamma_1$ profile}
}
\startdata
209101 & $0.236^{+0.707}_{-0.193}$ & 0.074 & & $71^{+15}_{-24}$  & 51  & & $668^{+160}_{-204}$  & 577  & & $0.320^{+0.218}_{-0.099}$ & 0.482 \\
209102 & $0.137^{+0.532}_{-0.109}$ & 0.083 & & $73^{+20}_{-28}$  & 60  & & $772^{+235}_{-131}$  & 643  & & $0.396^{+0.173}_{-0.160}$ & 0.520 \\
209103 & $0.306^{+0.645}_{-0.227}$ & 0.107 & & $104^{+20}_{-34}$ & 78  & & $861^{+197}_{-131}$  & 835  & & $0.688^{+0.286}_{-0.216}$ & 0.636 \\
209104 & $0.152^{+0.463}_{-0.091}$ & 0.102 & & $64^{+21}_{-28}$  & 57  & & $681^{+82}_{-82}$    & 608  & & $0.831^{+0.269}_{-0.185}$ & 0.773 \\
209105 & $0.067^{+0.342}_{-0.046}$ & 0.071 & & $59^{+21}_{-24}$  & 60  & & $969^{+142}_{-135}$  & 621  & & $0.302^{+0.083}_{-0.069}$ & 0.296 \\
209106 & $0.349^{+0.641}_{-0.235}$ & 0.111 & & $81^{+16}_{-24}$  & 64  & & $670^{+148}_{-135}$  & 684  & & $1.095^{+0.775}_{-0.392}$ & 0.761 \\
209107 & $0.274^{+0.514}_{-0.162}$ & 0.105 & & $133^{+33}_{-46}$ & 106 & & $1313^{+188}_{-197}$ & 1189 & & $0.737^{+0.239}_{-0.159}$ & 0.514 \\
209108 & $0.138^{+0.475}_{-0.084}$ & 0.084 & & $118^{+42}_{-49}$ & 106 & & $1229^{+208}_{-161}$ & 1208 & & $0.368^{+0.123}_{-0.098}$ & 0.318 \\
209109 & $0.223^{+0.633}_{-0.179}$ & 0.066 & & $111^{+22}_{-36}$ & 82  & & $1320^{+338}_{-259}$ & 948  & & $0.268^{+0.089}_{-0.072}$ & 0.318 \\
\enddata
\end{deluxetable*}

We fitted 10,000 realizations of the oscillation frequencies of all 12 targets to infer their helium ionization zone properties and associated uncertainties. The left panels of Figure~\ref{fig:He_sign_compare} present combined fits to the helium ionization zone and the base of the envelope convection zone signatures for two targets. The top panel displays a relatively clear helium signature, while the bottom panel reveals a weak signature where the variations are consistent with zero given the uncertainties. As shown in the right panels, the strength of the helium signature is directly reflected in the average amplitude distributions derived from 10,000 Monte Carlo simulations. For the target in the bottom panels, $\langle A_\mathrm{He} \rangle \approx 0$ (more precisely $\le 10^{-8}$ $\mu$Hz) in more than 8,000 realizations, compared to only about 1,800 for the target in the top panels. Visual inspection of the fits confirms that the fraction of realizations falling into the near-zero $\langle A_\mathrm{He} \rangle$ bin increases for stars with lower S/N (dropping to exactly zero for the benchmark \textit{Kepler} target, 16~Cyg~A). Therefore, a large pile-up at zero indicates that the helium signature is statistically insignificant, as it is buried within the frequency uncertainties, preventing its reliable detection. We therefore exclude three targets from our sample whose fits return $\langle A_\mathrm{He} \rangle \le 10^{-8}$ $\mu$Hz in over 50\% (5,000) of the realizations. 

\begin{figure}
    \plotone{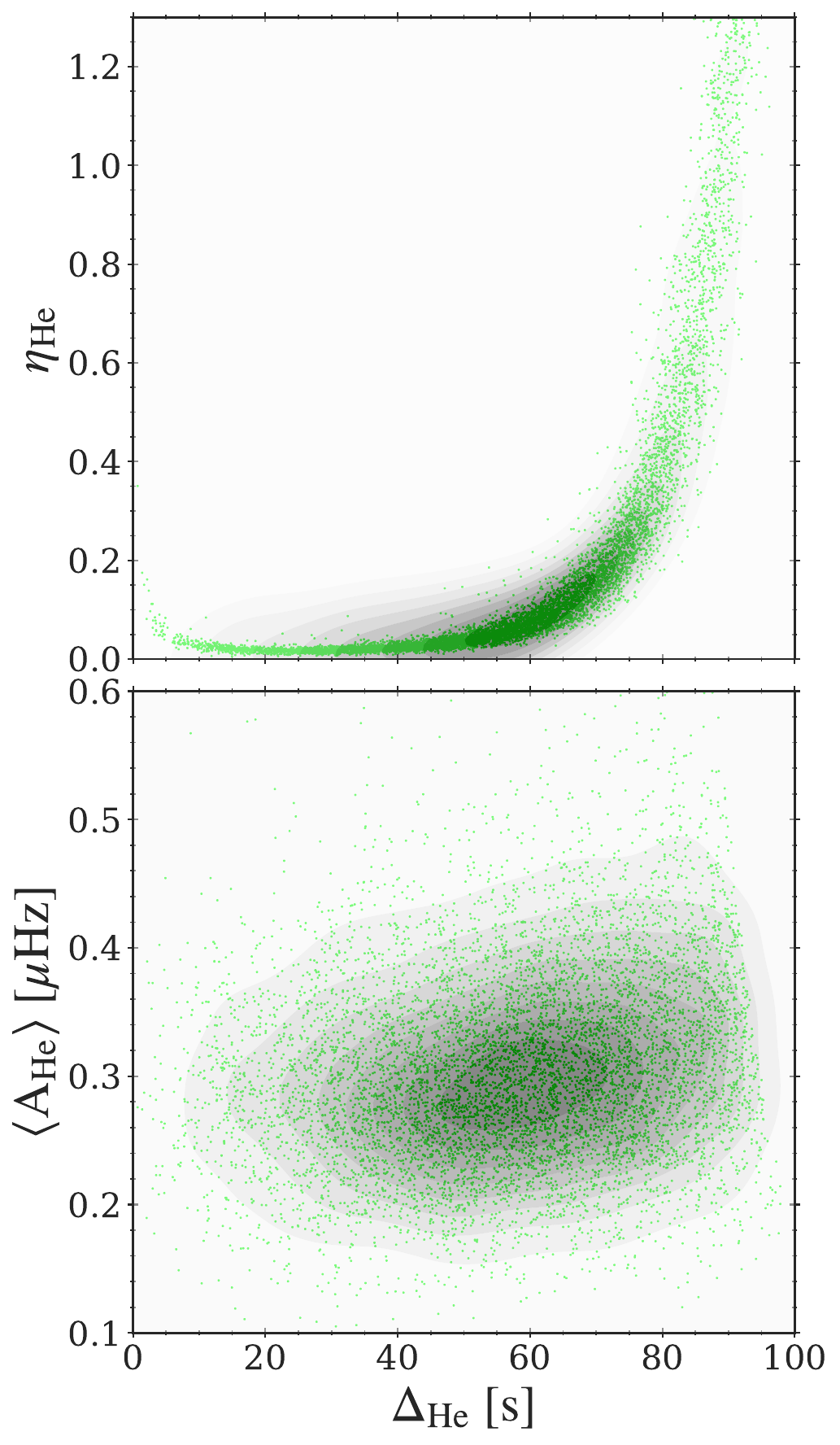}
    \caption{Peak height (top panel) and average amplitude (bottom panel) as a function of the acoustic width for the reference target (209105). Green dots represent the inferred helium glitch properties for frequency realizations yielding a non-zero average amplitude ($> 10^{-8}\,\mu\mathrm{Hz}$). The filled contours display a 2D kernel density estimation, illustrating the underlying distribution of the points.}
    \label{fig:Scatter}
\end{figure}

For the final sample of nine targets, shown by diamond symbols in Figure~\ref{fig:Kiel}, we calculate the helium ionization zone parameters ($\eta_\mathrm{He}$, $\Delta_\mathrm{He}$, $\tau_\mathrm{He}$, and also $\langle A_\mathrm{He} \rangle$) exclusively from realizations yielding a non-zero average amplitude ($> 10^{-8}$ $\mu$Hz). The underlying properties of the stellar models for this final sample of 9 targets are listed in Table~\ref{tab:fundamental_params}, while the inferred helium glitch properties are reported in Table~\ref{tab:glitch_params}. As shown in the table, the inferred $\eta_\mathrm{He}$ exhibits large, highly asymmetric uncertainties, whereas $\langle A_\mathrm{He} \rangle$, $\Delta_\mathrm{He}$, and $\tau_\mathrm{He}$ are well determined, with median precisions of 28\%, 29\%, and 16\%, respectively. The poor constraint on $\eta_\mathrm{He}$ results from its strong correlation with $\Delta_\mathrm{He}$, as shown in the top panel of Figure~\ref{fig:Scatter}. In contrast, the bottom panel demonstrates that $\langle A_\mathrm{He} \rangle$ has nearly no correlation with $\Delta_\mathrm{He}$. Interestingly, all targets within the effective temperature range $5800 \lesssim T_\mathrm{{eff}} \lesssim 6300\,\mathrm{K}$ yield robust detections of the ionization glitch signature (see Figure~\ref{fig:Kiel}), suggesting that this regime is particularly favorable for ionization-glitch signature characterizations with future PLATO observations.

\begin{deluxetable}{cccc}
\tablecaption{Helium glitch parameters for the reference target (ID 209105) obtained by fitting the Gaussian profile (Equation~\ref{eq:delta_gamma_by_gamma}) to the $\Gamma_1$ hump of its underlying stellar model, assuming three different background profiles (A, B, and C; see Figure~\ref{fig:Gamma1_profile}). See text for details.}\label{tab:bckgrd}
\tablehead{
\colhead{Background} &
\colhead{$\eta_\mathrm{He}$} &
\colhead{$\Delta_\mathrm{He}$ [s]} &
\colhead{$\tau_\mathrm{He}$ [s]}
}
\startdata
A & 0.060 & 53 & 627 \\
B & 0.071 & 60 & 621 \\
C & 0.079 & 68 & 615 
\enddata
\end{deluxetable}

\subsection{Self-consistency of the theoretical formalism}
\label{sec:Self_cons}
In this section, we investigate whether the inferred glitch parameters---$\eta_\mathrm{He}$, $\Delta_\mathrm{He}$, and $\tau_\mathrm{He}$---accurately recover the local properties of the $\Gamma_1$ peak within statistical and anticipated systematic uncertainties, thereby demonstrating the self-consistency of the theoretical formalism used.

Taking our reference target (ID 209105) as an example, we demonstrate the estimation of $\Delta_\mathrm{He}$, $\tau_\mathrm{He}$, and $\eta_\mathrm{He}$ from the $\Gamma_1$ profile (see Figure~\ref{fig:Gamma1_profile}). For the detailed approach, we refer the reader to the study by \citet{Advi25}. To extract the $\Delta\Gamma_1/\Gamma_{1,0}$ profile, we define a smooth reference background (Background B; see the left panel) by fitting a cubic polynomial to two 100~s segments of the $\Gamma_1$ profile---centered at 300~s and 700~s ---located on either side of the peak. These segments are selected somewhat arbitrarily based on visual inspection of the hump in the $\Gamma_1$ profile of the target. To the right of the peak, the drop is sharp and the subsequent rise is smooth before flattening out; any segment along this smoothly rising portion is a reasonable choice. In contrast, the drop to the left of the peak is more extended and exhibits a slight change in slope just below the first helium ionization region. We therefore select a segment immediately below this change in slope for the reference background B. To quantify the systematic uncertainty on the derived parameters introduced by this specific background choice, we compute two additional backgrounds, referred to as backgrounds A and C, by shifting the left segment by $\pm 50$ s. Note that the inferred parameters are more robust to shifts in the right segment than in the left segment, provided the right segment remains along the smooth rising portion; we therefore keep it fixed. For each of the three background configurations, we calculated the corresponding $\Delta\Gamma_1/\Gamma_{1,0}$ profile and fitted it with a Gaussian function (see the right panel) to determine $\eta_\mathrm{He}$, $\Delta_\mathrm{He}$, and the location of the peak. Finally, estimating $\tau_\mathrm{He}$ requires locating the acoustic surface, which does not coincide with the photosphere but rather lies above it in the stellar atmosphere. Following the approach of \citet{Balm90} as implemented by \citet{Advi25}, we determine the position of this boundary and calculate $\tau_\mathrm{He}$. Table~\ref{tab:bckgrd} lists the helium glitch properties for the reference target, derived across the three different background choices. The height and acoustic width exhibit systematic dependence, resulting in variations of approximately 0.010 ($\sim$14\%) and 8 s ($\sim$13\%), respectively. In contrast, the acoustic depth is robust against background uncertainties, showing a variation of about 6~s ($\sim$1\%) around the value obtained with background B (estimated as half the absolute difference between the values from backgrounds A and C). A systematic uncertainty of a few tens of seconds remains for $\tau_\mathrm{He}$ as well, stemming from residual uncertainty in the location of the acoustic surface \citep{Advi25}.

\begin{figure*}
    \plotone{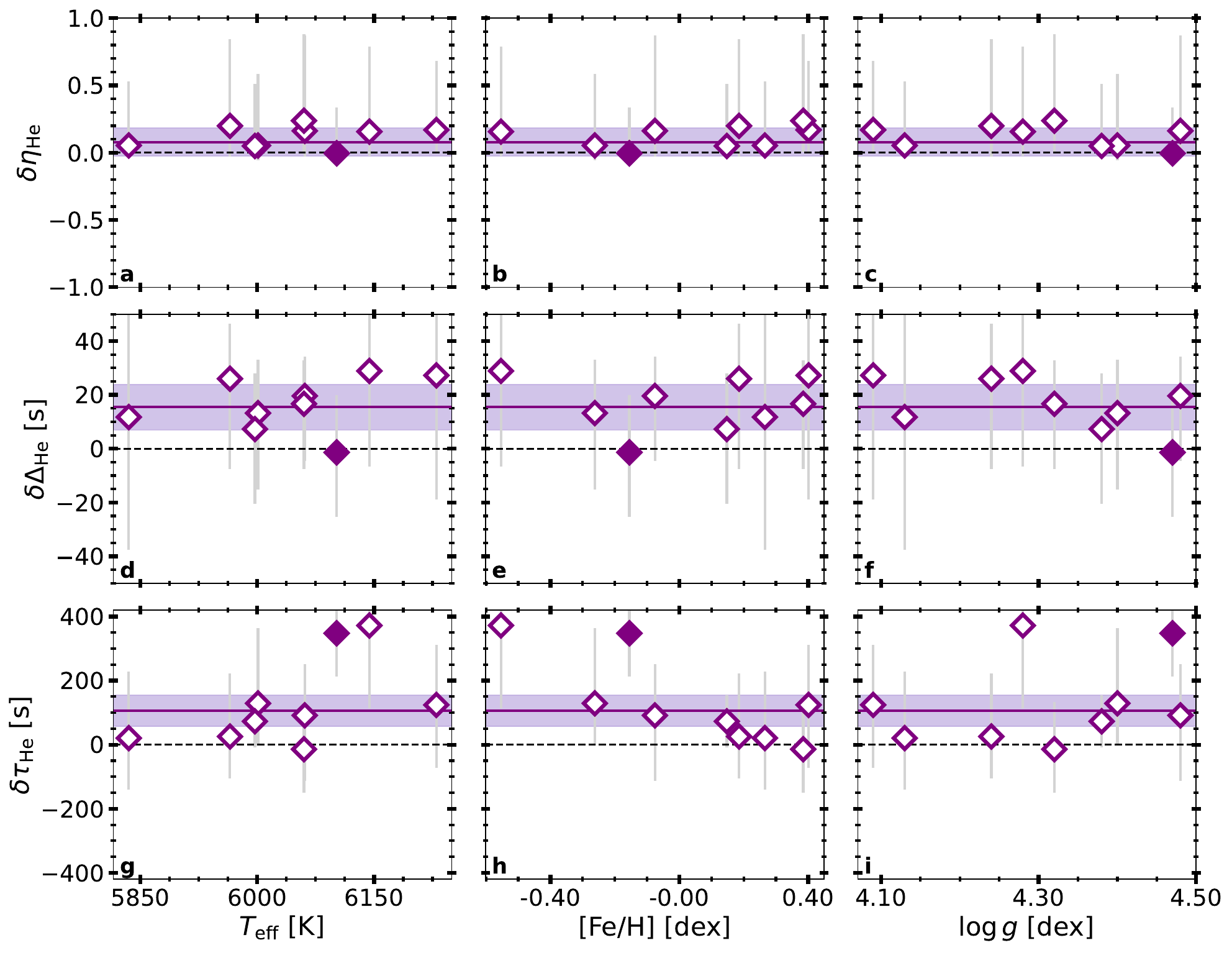}
    \caption{Differences between the inferred helium glitch parameters and the corresponding estimated parameters from the underlying $\Gamma_1$ profile for all nine targets in our sample. The three rows display these differences for the $\Gamma_1$ peak height (top), acoustic width (middle), and acoustic depth (bottom). The three columns present them as a function of effective temperature (left), surface metallicity (middle), and logarithm of surface gravity (right). In all panels, the individual differences are denoted by diamonds, with the filled diamond denoting the reference target (ID 209105). The solid horizontal lines and associated shaded regions indicate the weighted means of the differences and their $1\sigma$ uncertainties, respectively, while the dashed horizontal lines mark the zero-difference level.}
    \label{fig:Parameter_comparison}
\end{figure*}

Using their underlying $\Gamma_1$ profiles and assuming a background similar to the reference Background B, we extracted $\eta_{\mathrm{He}}$, $\Delta_{\mathrm{He}}$, and $\tau_{\mathrm{He}}$ for the remaining eight targets. The resulting parameters are listed in Table~\ref{tab:glitch_params}. Figure~\ref{fig:Parameter_comparison} shows the differences between the helium ionization region parameters inferred from the helium signature analysis and those obtained directly from the $\Gamma_1$ profile, plotted as functions of $T_\mathrm{eff}$, $[\mathrm{Fe}/\mathrm{H}]$, and $\log g$. Overall, most inferred parameter values are statistically consistent within $1\sigma$ with the corresponding values obtained from the $\Gamma_1$ profiles. However, note that the inferred values for $\eta_\mathrm{He}$ have large and asymmetric uncertainties, and they tend to be systematically larger than those obtained from the $\Gamma_1$ profile, with relative differences of order unity. This behavior is a result of the strong covariance between $\eta_\mathrm{He}$ and $\Delta_\mathrm{He}$ as discussed above. We observe small systematic biases, particularly in $\Delta_\mathrm{He}$ and $\tau_\mathrm{He}$ (at about 2$\sigma$ levels), as demonstrated by their weighted mean residuals of $15 \pm 8$ s and $106 \pm 49$ s, respectively. These weighted mean residuals and their associated uncertainties are calculated as:
    \begin{equation}
        \label{eq:weighted_mean_residual}
        \bar{y} =
        \frac{\displaystyle\sum_{i=1}^{N} y_i / \sigma_i^2}
        {\displaystyle\sum_{i=1}^{N} 1 / \sigma_i^2},
        \qquad
        \sigma_{\bar{y}} =
        \left(\sum_{i=1}^{N} 1 / \sigma_i^2 \right)^{-1/2},
    \end{equation}
where $N$ is the total number of stars, $y_i$ is the residual between the inferred and profile-fitted values for the $i$th star, and $\sigma_i$ denotes the symmetrized uncertainty (the average of the positive and negative errors) on the inferred value. As discussed earlier, this is partly expected due to two main sources of systematic uncertainty: the impact of the $\Gamma_1$ background choice on the acoustic width, and the effect of the residual uncertainty in locating the acoustic surface on the acoustic depth. Moreover, we cannot rule out the contribution of systematic uncertainties arising from correlations among the helium glitch parameters and potential inaccuracies in Eq.~\ref{eq:delta_nu_he}. Finally, we find no significant trends in the residuals as a function of spectroscopic observables, with a possible exception for $\tau_\mathrm{He}$ as a function of $[\mathrm{Fe}/\mathrm{H}]$.

\begin{figure}
    \plotone{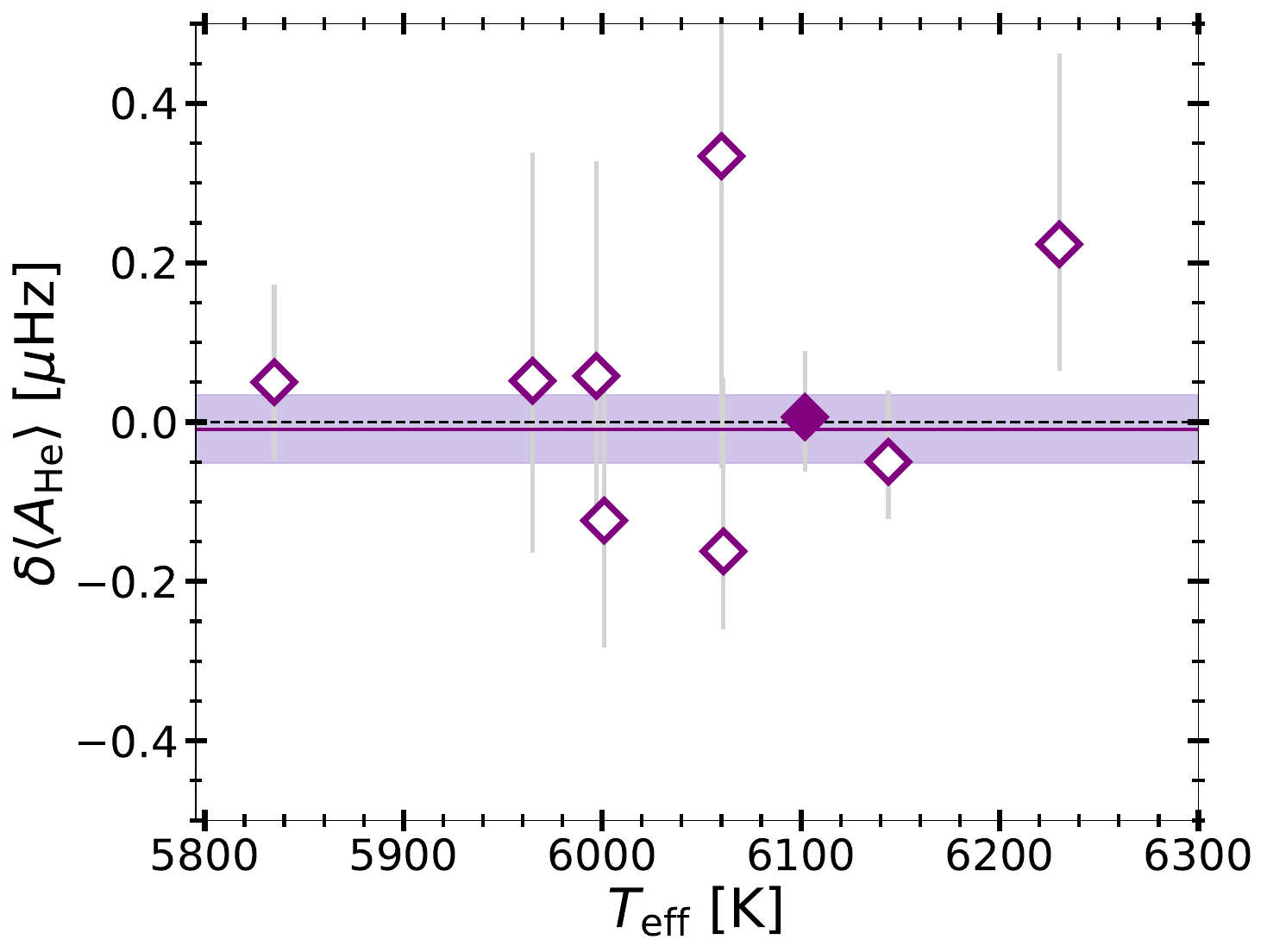}
    \caption{Difference between the inferred average amplitude of the helium signature and the corresponding value indirectly derived from the $\Gamma_1$ profile for the nine targets in our sample, plotted as a function of effective temperature. Individual differences are indicated by diamonds, with the filled diamond representing the reference target (ID 209105). The solid horizontal line and associated shaded region represent the weighted mean of the differences and its $1\sigma$ uncertainty, respectively, while the dashed horizontal line marks zero difference.\label{fig:Cal_avg_Amp}}  
\end{figure}

Although $\langle A_{\rm He} \rangle$ cannot be calculated directly from the $\Gamma_1$ profile, we compute it via Equation~\ref{eq:avg_amp} using the derived $\eta_\mathrm{He}$ and $\Delta_\mathrm{He}$. As shown in Figure~\ref{fig:Cal_avg_Amp}, the inferred $\langle A_{\rm He} \rangle$ values from the helium signature show excellent agreement with those indirectly derived from the $\Gamma_1$ profile, with most targets consistent well within $1\sigma$. Furthermore, the weighted mean residual is statistically negligible ($-0.009\pm0.043\,\mu$Hz). Thus, the systematic uncertainties on the individual fitted parameters, $\eta_\mathrm{He}$ and $\Delta_\mathrm{He}$, largely cancel out, providing the average amplitude robustly constrained by the oscillation frequencies. This also indicates that the dominant contribution to the previously noted small systematic uncertainties in the helium glitch parameters may stem from their intrinsic correlations.

This analysis supports the internal consistency of the adopted theoretical formalism, given the quality of the data used. For practical applications such as stellar modeling, we emphasize that the helium glitch parameters are determined consistently for both observations and models using the corresponding set of oscillation frequencies; consequently, the aforementioned systematic uncertainties associated with parameter values derived from the $\Gamma_1$ profile do not enter the determination of the glitch parameters. However, surface effects remain a potential source of systematic uncertainty, which we quantify in the next section.

\begin{figure}
    \plotone{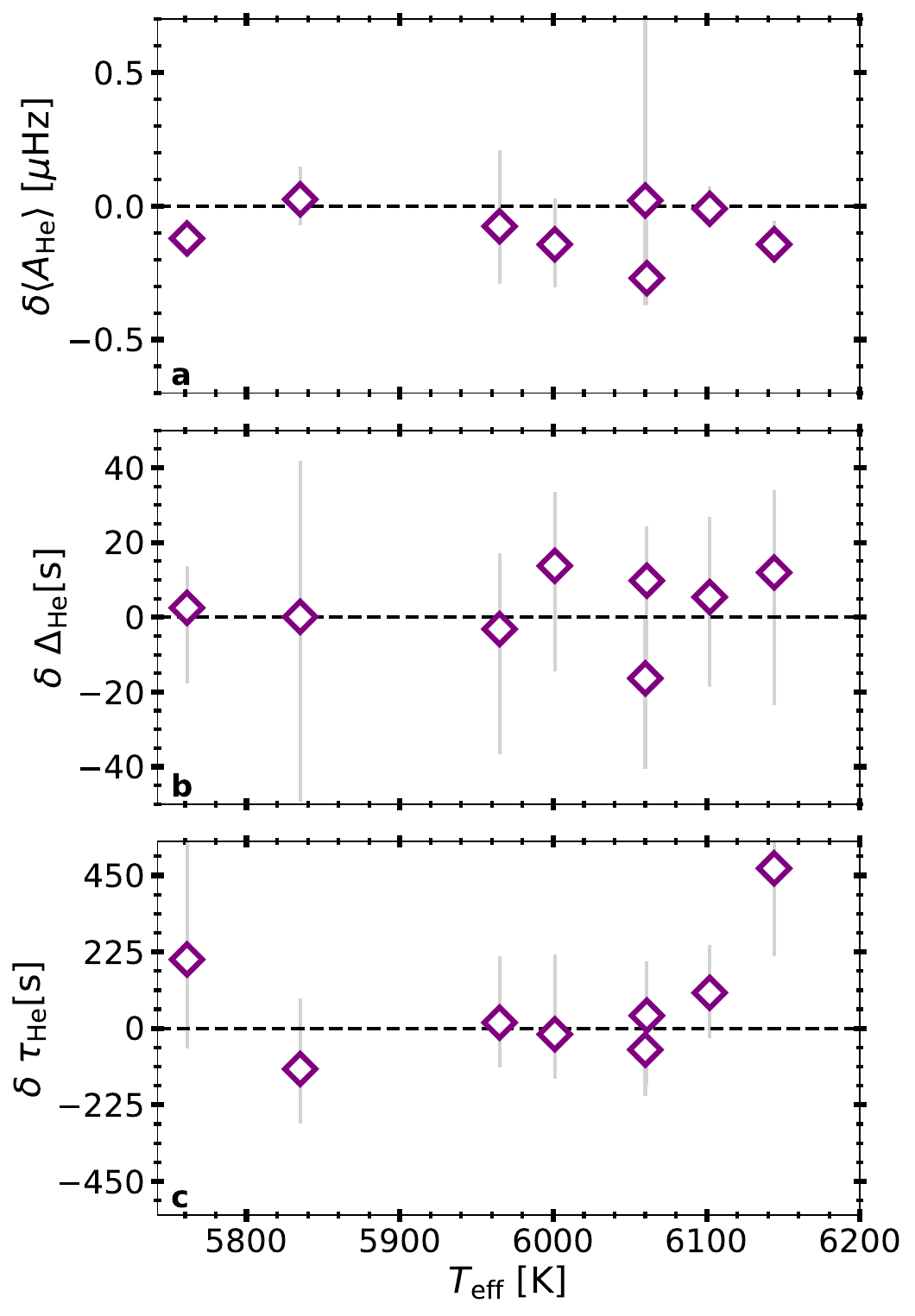}
    \caption{Differences between the helium glitch parameters obtained with and without surface effects as a function of effective temperature for the eight retained targets (see text for details). The diamonds denote the parameter differences for individual stars, while the error bars represent the corresponding $1\sigma$ uncertainties derived from the analysis including surface effects. The dashed horizontal lines mark the zero-difference level.}
    \label{fig:Sur_eff}
\end{figure}

\subsection{Impact of surface effects on helium glitch properties}
\label{sec:Sur_eff}
To assess the impact of surface effects, we revisit our sample of 12 stars from Section~\ref{sec:Simu_data}. One star lies outside the shaded region in Figure~\ref{fig:Kiel} and therefore cannot be simulated with surface effects. The remaining 11 stars were originally simulated with surface effects; we now regenerate their light curves without them using PSLS and extract their oscillation frequencies with PBjam. Of the eleven targets, eight were retained; one was excluded due to an insufficient number of modes, and the other two because $\langle A_\mathrm{He} \rangle \le 10^{-8}~\mu\mathrm{Hz}$ in more than 50\% of their frequency realizations in our Monte Carlo simulations. Although the inclusion or exclusion of surface effects should not, in principle, affect intrinsic data quality, the injection of different noise and systematic errors---coupled with their nonlinear propagation from the light curve to the calculated frequencies---can cause statistical fluctuations in the extracted quality, ultimately resulting in the inclusion and exclusion of certain targets near the detection threshold. Consequently, two of the nine targets in the previous section fail to meet our detection criteria when surface effects are excluded, while one of the three excluded targets satisfies the criteria.

For the retained eight targets, Figure~\ref{fig:Sur_eff} displays the differences in $\langle A_\mathrm{He} \rangle$, $\Delta_\mathrm{He}$, and $\tau_\mathrm{He}$ obtained with and without surface effects, plotted as a function of $T_\mathrm{eff}$. Note that we now adopt the average amplitude rather than the peak height, as its robust determination makes it the preferred parameter in stellar modeling. The parameters agree within 1$\sigma$ across the sample, with the exception of the coolest and the hottest targets. Such stars with temperatures at either edge often exhibit a bimodal solution when fitting oscillation frequencies---a typical consequence of poorer data quality---resulting in an agreement within 2$\sigma$. Thus, given the precision of the simulated data, we find no statistically significant global bias in the inferred helium glitch parameters due to surface effects.

\subsection{Impact of observational conditions on helium signature detection}
\label{sec:Obs_cond}
\begin{figure}
    \plotone{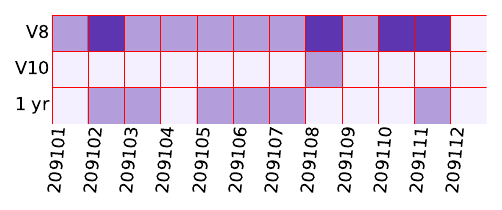}
    \caption{Detectability of the helium signature under different observational configurations for all 12 targets in our sample. The columns represent individual targets identified by their IDs at the bottom of each column, while the rows correspond to different observational scenarios: a bright magnitude ($V = 8$, top), a fainter magnitude ($V = 10$, middle), and a shorter observational baseline of 1~yr (bottom). Light purple cells indicate cases where the helium glitch signature is reliably detected, whereas white cells denote non-detections. Dark purple cells correspond to configurations where the PSLS introduces more systematic uncertainty than expected for the PLATO mission (see text for details).}
    \label{fig:Heatmap}
\end{figure}

To further assess the detectability of the helium signature using PLATO, we investigate the impact of target brightness and observing duration by considering additional apparent magnitudes of $V = 8$ and $10$, along with an alternative observing baseline of $1\,\mathrm{yr}$. By varying one parameter at a time from our reference configurations, we regenerate synthetic data for the 12 stars from Section~\ref{sec:Simu_data}, resulting in a total of 36 cases. Applying our standard selection criteria and quality checks, Figure~\ref{fig:Heatmap} summarizes the detectability of the helium signature. The signature is successfully detected for all targets with $V = 8$, except for four where PSLS injects more systematic uncertainty than expected for the PLATO mission, precluding further frequency extraction using PBjam and subsequent glitch analysis. As described by \citet{Samd19}, residual errors from the simulated pointing drift can be substantial in certain realizations, thereby introducing significant systematic uncertainties. Conversely, the signature is recovered in only one target at $V = 10$, highlighting the rarity of successful detections among such faint stars. Consequently, PLATO helium-glitch analysis will be primarily feasible for the brighter P2 sample ($V \le 8.5$). Finally, when considering the 1 yr observing baseline, the helium signature remains detectable for six of the targets. As expected, the helium signature remains undetectable for target ID 209112 across all configurations, including the reference case, owing to its low effective temperature of 5394~K (rightmost open circle in Figure~\ref{fig:Kiel}).

\section{Summary and Conclusions}
\label{sec:Conclusion}
We generated 36 simulated light curves and their corresponding power spectra using the PSLS code across a broad parameter space: effective temperatures $T_\mathrm{eff} \in [5000, 7000]\,\mathrm{K}$, surface gravities $\log g > 4$, and ages $< 14\,\mathrm{Gyr}$. These simulations were specifically designed to reflect the data quality anticipated for the upcoming PLATO mission; in particular, they represent targets with an apparent visual magnitude of $V = 9$, an observational baseline of 2~yr, and a sampling cadence of 25~s. Utilizing these power spectra alongside the PBjam package, we extracted the frequencies of the radial, dipole, and quadrupole modes. From this initial set, we selected a final sample of nine targets with high-quality seismic data and sufficiently strong helium signatures, enabling us to infer the properties of the helium ionization zone using the GlitchPy package. 

The average amplitude of the helium signature, as well as the acoustic width and acoustic depth of the helium ionization region, was shown to be robustly constrained using PLATO-like data, achieving median precisions of 28\%, 29\%, and 16\%, respectively, for our final sample. Furthermore, we showed that the helium signature can be reliably detected in simulated PLATO data for targets with an apparent magnitude of $V = 9$ and effective temperatures in the range $T_\mathrm{eff} \in [5800, 6300]\,\mathrm{K}$---a range we anticipate will broaden for brighter stars.

We utilized the $\Gamma_1$ profiles from the underlying stellar models of all nine stars in our sample to determine the local properties of the $\Gamma_1$ peak---namely, its height, acoustic width, and acoustic depth---and compared them with the corresponding values inferred from the helium signature. The two determinations were mostly consistent within $1\sigma$ for all parameters across the sample. While small systematic offsets were observed in the acoustic width and depth, these are anticipated given the systematic uncertainties inherent to the values derived from the $\Gamma_1$ profile, which arise from both its smooth background component and the acoustic surface. Together with the average-amplitude comparison, these results highlight the internal consistency of the adopted glitch formalism.

Given the critical role of surface effects in stellar modeling, we systematically investigated their influence on the derived helium glitch parameters by analyzing simulated light curves both with and without these effects. We found excellent agreement between the two sets of values---generally well within $1\sigma$---with no statistically significant global bias due to surface effects, given the precision of the simulated data used.

Finally, we tested the detectability of the helium signature under varying observational configurations. To this end, we generated new simulated light curves for all nine targets, altering one parameter at a time to reflect apparent magnitudes of $V = 8$ and $10$, as well as a shorter baseline of 1~yr. We demonstrated that while it is difficult to detect the helium signature in faint targets ($V = 10$), it is reliably recovered in brighter stars ($V = 8$) and in datasets with a reduced 1-year baseline. Our study establishes that we can expect robust detections of the ionization-region glitch signature across a large sample of stars using future PLATO data. Crucially, this work will help define the criteria used by the PLATO SAS pipeline to determine when to execute the helium-glitch analysis. In a subsequent study, we will investigate the precision and accuracy of stellar masses, radii, ages, and compositions derived from these helium glitch properties alongside standard spectroscopic and seismic observables. Ultimately, in the PLATO era, these precise and accurate measurements will enable the rigorous characterization of exoplanetary systems and help unravel the chemical evolution of the Milky Way.

\begin{acknowledgments}
K.V. acknowledges support from the Council of Science and Technology, Uttar Pradesh (project Id.: 3368 and sanction No.: CST/D-818) and the Indian Space Research Organisation through the Regional Academic Centre (sanction letter No.: ISRO/RES/RAC-S/IITBHU/2025-26). The support and the resources provided by PARAM Shivay Facility under the National Supercomputing Mission, Government of India at the Indian Institute of Technology, Varanasi are gratefully acknowledged. Funding for the Stellar Astrophysics Centre was provided by The Danish National Research Foundation (grant agreement no. DNRF106). M.S.C acknowledges the support by Funda\c{c}\~ao para a Ci\^encia e Tecnologia (FCT) through national funds under the research grant UID/04434/2025 (DOI 10.54499/UID/04434/2025) and by Centro de Astrof\' isica da Universidade do Porto. The research work at the Udaipur Solar Observatory, Physical Research Laboratory is supported by Department of Space, Govt. of India. During the preparation of this work, the authors utilized Gemini to assist with language polishing, structural copyediting, and \latex\ formatting of the manuscript. After using this tool, the authors reviewed and edited the content as needed and take full responsibility for the content of the publication. We thank the referee for his/her careful reading of the manuscript and for providing insightful comments.
\end{acknowledgments}

\section*{Data availability}
\label{sec:data availability}
\noindent
The used MESA work directory is publicly available on Zenodo: \dataset[10.5281/zenodo.22890518]{https://doi.org/10.5281/zenodo.22890518}.
Our input data, configuration files, and analysis scripts for PSLS, PBjam, and GlitchPy are publicly available on Zenodo: \dataset[10.5281/zenodo.25003757]{https://doi.org/10.5281/zenodo.25003757}.

\begin{contribution}
A.M. generated the simulated data, performed the glitch analysis, and wrote the initial draft of the manuscript. A.G. determined the helium ionization zone parameters from the first adiabatic index profile, and assisted A.M. with preparing the initial draft. K.V. conceived the idea, supervised the project, developed the GlitchPy code, provided scientific and methodological guidance to A.M. and A.G. throughout the study, and extensively revised and polished the manuscript. M.L.W., M.S.C., S.D., M.B.N., R.S., R.-M.O., D.R., K.B., M.J.G., B.K., and P.S.H. contributed to the scientific interpretation of the results and reviewed the manuscript. Furthermore, M.B.N. leads the development of the PBjam software used in this work, and R.S. led the development of the PSLS code used to generate the simulated data. All authors discussed the results and approved the final version of the manuscript.
\end{contribution}

\software{ADIPLS \citep{Chri08}, GlitchPy \citep{Verm22}, MESA \citep{Paxt19}, PBjam \citep{Niel21,Niel25}, PSLS \citep{Samd19}}

\appendix

\section{Input physics used for stellar model calculations}
\label{sec:Input_physics}
For the microphysics, we incorporated the OPAL equation of state \citep{Roge02}, high-temperature opacities from the Opacity Project \citep{Badn05, Seat05} supplemented by low-temperature opacity tables \citep{Ferg05}, and the classical solar metallicity mixture \citep{GS98}. Nuclear reaction rates were adopted from the NACRE compilation \citep{Angu99}, except for the $^{14}\mathrm{N}(p,\gamma)^{15}\mathrm{O}$ and $^{12}\mathrm{C}(\alpha,\gamma)^{16}\mathrm{O}$ reactions, which utilized updated rates from \citet{Imbr05} and \citet{Kunz02}, respectively.

For the macroscopic transport processes, atomic diffusion---encompassing the settling of helium and heavy elements---was implemented \citep{Thou94}. Convective overshoot at all radiative--convective boundaries was treated using an exponential prescription \citep{Herw00}. Furthermore, we applied turbulent mixing at the base of the envelope convection zone \citep{Rich00} following an established prescription \citep{Verm19b}. Consistent with their established lower limit and accounting for the effects of radiative accelerations \cite{moed22}, we adopted an envelope mixed mass of $7 \times 10^{-4}\,M_{\odot}$.


\end{document}